\documentclass[
  dvipdfmx,
  fp,
  twocolumn
]{jpsj3}
\usepackage{txfonts}
\usepackage{amssymb,bm,mathtools,accents}
\usepackage{graphicx}
\usepackage{dcolumn}
\usepackage{xcolor}
\usepackage{ulem}
\usepackage{url}

\title{Odd-Frequency Cooper Pairs and Instability of Superconductivity}
\author{Tomoya Sano\thanks{t.sano2001@gmail.com}, Akihiro Sasaki, and Yasuhiro Asano}
\inst{Department of Applied Physics, Hokkaido University, Sapporo 060-8628, Japan}

\abst{
  A uniform superconductor changes its thermal and electromagnetic properties 
  under various potentials such as a magnetic field and external pressure. 
  Such potentials induce pairing correlations 
  that belong to a different symmetry class from that of the pair potential. 
  It has been established that 
  induced odd-frequency Cooper pairs decrease the superfluid weight 
  and modify the electromagnetic properties such as penetration length and phase stiffness.
  We will show that 
  induced odd-frequency pairs modify also thermodynamic properties 
  such as the transition temperature and the gap size.
  This conclusion is valid for all weak-coupling superconductors. 
  We also discuss the common mathematical structure 
  in the anomalous Green's function that explains
  Zeeman-field-induced superconductivity and pressure-induced superconductivity.
}

\begin{document}
\maketitle

\section{Introduction} \label{sec:introduction}
Superconductors exhibit various responses to external potentials.
Here, let us consider a Zeeman field $\bm{H}$ as an example of an external potential.
The Zeeman field usually makes the spin-singlet superconducting state unstable 
because it lifts the Kramers degeneracy on the Fermi surface.
As a consequence, the transition temperature $T_c$ of a spin-singlet superconductor 
decreases in Zeeman fields~\cite{clogston:prl1962,chandrasekhar:apl1962,sarma:jpcs1963}.
The situation is more complicated in a spin-triplet superconductor,
where the spin of a Cooper pair lies perpendicular to the $\bm{d}$ vector.
Thus, the Zeeman field for $\bm{H} \parallel \bm{d}$ 
flips the spin of a Cooper pair and decreases $T_c$.
In contrast, the Zeeman field for $\bm{H} \perp \bm{d}$ does not affect
the spin of a Cooper pair and does not change $T_c$.
The spin configuration of a Cooper pair can give a simple physical picture 
that explains the thermodynamic stability and instability of superconducting states in Zeeman fields.
However, such a phenomenological argument cannot explain 
the mechanism of Zeeman-field-induced superconductivity (ZFIS),
where superconducting phases appear in high Zeeman fields.
The effect has been observed in various materials such as
Eu-based compounds~\cite{meul:prl1984}, organic materials~\cite{uji:nat2001},
heavy-fermion superconductors~\cite{aoki:jpsj2009,aoki:jpsj2019,aoki:jpsj2020},
twisted bilayer graphene~\cite{cao:nat2021}, nickelates~\cite{yang:nat2026}, 
and an interface superconducting state~\cite{maryenko:sciadv2026}.
The rich variety of materials suggests that there may be more than one mechanism for ZFIS.
For instance, the Jaccarino-Peter compensation effect~\cite{jaccarino:prl1962} is a widely accepted mechanism.

In previous papers, we proposed theoretical models 
for weak-coupling superconductors that exhibit ZFIS or reentrant superconductivity (RS),
and explained the mechanisms by introducing the concept
of odd-frequency Cooper pairing~\cite{berezinskii:jetplett1974}.
The Zeeman field induces various pairing correlations other than
the principal pairing correlation that forms the pair potential.
We found that induced Cooper pairs belonging to the odd-frequency symmetry class
decrease the superfluid weight $Q$ and make the superconducting state unstable.
The suppression of $T_c$ can be considered a consequence of the suppression of $Q$.
However, the direct relationship between them is still missing for the following reasons.
Both the principal and induced pairing correlations contribute to $Q$, 
which characterizes the electromagnetic properties of a superconductor 
such as the penetration length of a magnetic field and the phase stiffness.
However, only the principal pairing correlation 
contributes to thermodynamic properties through $T_c$ and the amplitude of the pair potential.
Thus, $Q$ and $T_c$  are understood to represent qualitatively different properties of superconductors.
This may be true, but a theoretical study suggested the simultaneous suppression 
of $T_c$ and $Q$ due to odd-frequency pairs in two-band superconductors~\cite{asano:prb2015}.
Independently, a paper derived
a mathematical condition for the potentials that decrease $T_c$ 
in several specific theoretical models~\cite{ramires:prb2018}.
The authors referred to such a condition as \textit{bad fitness}.
Another paper suggested that bad fitness represents the condition for the appearance of 
odd-frequency Cooper pairs in uniform superconductors~\cite{triola:annphys2020}.
Furthermore, recent studies have shown that the suppression of $Q$ due to induced odd-frequency Cooper pairs 
characterizes other thermodynamic instabilities,  
such as the discontinuous transition to a uniform superconducting phase~\cite{sato:prb2024}
and the appearance of a finite-momentum superconducting state~\cite{sato:arxiv2503}.
These facts strongly suggest the close relationship between 
the suppression of $Q$ and that of $T_c$.
This paper will make clear the direct relationships between them in a general model setting.

In this paper, we consider the normal state in which
an electron has internal degrees of freedom, such as spins, orbitals, and sublattices.
The potentials acting on an electron depend on such internal degrees of freedom.
We calculate the anomalous Green's function 
and derive the gap equation by solving the Gor'kov equation analytically.
The main conclusions are summarized as follows.
In a weak-coupling superconductor, all potentials can be classified into two types: 
potential X and potential O as shown in Eq.~\eqref{eq:V_Vx_Vo}.
The linearized gap equation in Eq.~\eqref{eq:gap_equation_only_O} indicates that 
$T_c$ decreases in the presence of potentials O.
The linearized anomalous Green's function in Eq.~\eqref{eq:f_1} indicates that 
potential O induces the pairing correlation belonging to the odd-frequency symmetry class.
The analysis of the superfluid weight in Eq.~\eqref{eq:Q} suggests that 
induced odd-frequency Cooper pairs decrease $Q$.
Therefore, odd-frequency Cooper pairs are physical objects that suppress both $T_c$ and $Q$. 
Potential X compensates for the suppression of $T_c$
due to potential O when potentials X and O do not commute with each other.
The last conclusion explains the Ising protection in transition metal dichalcogenide superconductors~\cite{sano:prb2026},
Zeeman-field-induced superconductivity~\cite{sano:arXiv2602,tabata:arXiv2611},
and pressure-induced superconductivity~\cite{sano:arXiv2610}.

This paper is organized as follows.
We explain our model in Sec.~\ref{sec:model}.
The linearized gap equation is analyzed in Sec.~\ref{sec:gap_equation}.
In Sec.~\ref{sec:series_expansion}, 
the direct contributions of the even- and odd-frequency Cooper pairs 
to the gap equation are discussed.
We show that induced odd-frequency Cooper pairs always suppresses superfluid weight in Sec.~\ref{sec:superfluid_weight}.
In Sec.~\ref{sec:discussion}, 
we discuss the relation between our results and those in previous studies.
The conclusion is given in Sec.~\ref{sec:conclusion}.
We use units of $k_{\mathrm{B}} = \hbar = c = 1$,
where $k_{\mathrm{B}}$ is the Boltzmann constant, and $c$ is the speed of light.

\section{Model} \label{sec:model}
The superconducting states are described by the Bogoliubov-de Gennes Hamiltonian
\begin{align}
  \check{H}_{\mathrm{BdG}} (\bm{k}) \label{eq:BdG_Hamiltonian}
  &=
  \begin{bmatrix}
    \hat{h} (\bm{k}) & \hat{\Delta} (\bm{k}) \\
    - \undertilde{\hat{\Delta}} (\bm{k}) & - \undertilde{\hat{h}} (\bm{k})
  \end{bmatrix}
  , \\
  \hat{h} (\bm{k})  \label{eq:hk_general}
  &=
  \xi_{\bm{k}} \hat{1} + \hat{V}_{\bm{k}}
  ,
\end{align}
where $\xi_{\bm{k}} = \bm{k}^2 / (2m) - \mu$ is the kinetic energy of an electron 
with $\mu$ being the chemical potential.
An electron has internal degrees of freedom such as spin, orbital, and sublattice. 
Here, $N$ is the number of such internal degrees of freedom. 
$N \times N$ and $2N \times 2N$ matrices are respectively denoted by 
$\hat{\cdots}$ and $\check{\cdots}$, and $\hat{1}$ is the $N \times N$ identity matrix.
The particle-hole conjugation of the function $X (\bm{k}, \omega_n)$
is defined by $\undertilde{X} (\bm{k}, \omega_n) \equiv X^* (- \bm{k}, \omega_n)$.
The first term in Eq.~\eqref{eq:hk_general} represents the dispersion
that are common for all the internal degrees of freedom.
The potentials represented by $\hat{V}_{\bm{k}}$ have the matrix structure depending on 
the internal degrees of freedom.
The pair potential is represented as
\begin{align}
  \hat{\Delta} (\bm{k}) = \Delta \hat{\Delta}_{\bm{k}} ,
\end{align}
where we factorize the amplitude of the pair potential $\Delta$ for the latter convenience
and consider unitary states $\hat{\Delta}_{\bm{k}}$
\begin{align}
  \hat{\Delta}_{\bm{k}}^\dagger \hat{\Delta}_{\bm{k}}
  =
  \hat{\Delta}_{\bm{k}} \hat{\Delta}_{\bm{k}}^\dagger
  =
  f (\bm{k}) \hat{1} . \label{eq:Delta_fk}
\end{align}
Here, $\langle f(\bm{k}) \rangle_{\mathrm{FS}} = 1$ is the normalized real function 
and $\langle \cdots \rangle_{\mathrm{FS}} \equiv \int \frac{d \Omega}{4 \pi}$
denotes the average on the Fermi surface in three dimensions.
We assume that $\hat{\Delta}_{\bm{k}}$ has only a single component.
The effects of the multi-component pair potentials are discussed separately in Sec.~\ref{sec:discussion}.
As shown in Appendix~\ref{appendix:potential}, without the loss of generality,
$\hat{V}_{\bm{k}}$ is decomposed into two parts as
\begin{align} 
  \hat{V}_{\bm{k}} = \hat{V}^X_{\bm{k}} + \hat{V}^O_{\bm{k}} , \label{eq:V_Vx_Vo}
\end{align}
where the potentials satisfy the relations
\begin{align}
  \hat{V}^X_{\bm{k}} \hat{\Delta}_{\bm{k}} 
  - 
  \hat{\Delta}_{\bm{k}} \undertilde{\hat{V}}^X_{\bm{k}}
  &=
  0 \label{eq:vx2} 
  , \\
  \hat{V}^O_{\bm{k}} \hat{\Delta}_{\bm{k}} 
  + 
  \hat{\Delta}_{\bm{k}} \undertilde{\hat{V}}^O_{\bm{k}}
  &=
  0 \label{eq:vo1} 
  .
\end{align}
For $\hat{V}^X_{\bm{k}}, \hat{V}^O_{\bm{k}} \neq 0$, 
we obtain the following relations
\begin{align}
  \hat{V}^X_{\bm{k}} \hat{\Delta}_{\bm{k}} 
  + 
  \hat{\Delta}_{\bm{k}} \undertilde{\hat{V}}^X_{\bm{k}}
  &\neq
  0 \label{eq:vx1} 
  , \\
  \hat{V}^O_{\bm{k}} \hat{\Delta}_{\bm{k}} 
  -
  \hat{\Delta}_{\bm{k}} \undertilde{\hat{V}}^O_{\bm{k}}
  &\neq
  0 \label{eq:vo2} .
\end{align}
Equation~\eqref{eq:vo2} corresponds to the bad fitness~\cite{ramires:prb2016,ramires:prb2018},
and the condition for the appearance of odd-frequency Cooper pairs~\cite{triola:annphys2020,kayatz:arXiv2609}.
In Sec.~\ref{sec:series_expansion}, we will demonstrate that the anomalous Green's function includes 
the odd-frequency pairing correlations under Eq.~\eqref{eq:vo2}.
As briefly discussed in the Introduction, $\hat{V}^X_{\bm{k}}$ and $\hat{V}^O_{\bm{k}}$
represent the matrix structures of potential X and O, respectively.

To analyze the stability of the superconducting state, we solve the Gor'kov equation given by
\begin{align}
  \left[ i \omega_n \check{1} - \check{H}_{\mathrm{BdG}} (\bm{k}) \right]
  \begin{bmatrix}
    \hat{G} & \hat{F} \\
    - \undertilde{\hat{F}} & - \undertilde{\hat{G}}
  \end{bmatrix}_{(\bm{k}, \omega_n)}
  =
  \check{1} , \label{eq:Gorkov_equation}
\end{align}
where $\check{1}$ is the $2N \times 2N$ identity matrix, and
$\omega_n = (2n + 1) \pi T$ is the fermionic Matsubara frequency
with $T$ and $n$ being a temperature and an integer, respectively.
By solving the Gor'kov equation near the transition temperature $T_c$,
we obtain the linearized anomalous Green's function
\begin{align}
  \hat{F}_0 (\bm{k}, \omega_n)  \label{eq:F0}
  =
  - \hat{G}^{\mathrm{N}} (\bm{k}, \omega_n)
  \hat{\Delta} (\bm{k})
  \undertilde{\hat{G}}^{\mathrm{N}} (\bm{k}, \omega_n) ,
\end{align}
where the normal-state Green's functions are obtained as
\begin{align}
  \hat{G}^{\mathrm{N}} (\bm{k}, \omega_n)   \label{eq:GN_electron}
  &=
  \left[
    ( i \omega_n - \xi_{\bm{k}} ) \hat{1}
    - 
    \hat{V}^X_{\bm{k}} - \hat{V}^O_{\bm{k}} 
  \right]^{-1}
  , \\
  \undertilde{\hat{G}}^{\mathrm{N}} (\bm{k}, \omega_n)  \label{eq:GN_hole}
  &=
  - \left[
    ( i \omega_n + \xi_{\bm{k}} ) \hat{1}
    +
    \undertilde{\hat{V}}^X_{\bm{k}} + \undertilde{\hat{V}}^O_{\bm{k}}
  \right]^{-1} .
\end{align}
By applying the relations in Eqs.~\eqref{eq:vx2} and \eqref{eq:vo1}, 
the linearized anomalous Green's function becomes 
\begin{align}
  &\hat{F}_0 (\bm{k}, \omega_n)  \label{eq:F0_M1M2}
  =
  - \hat{M}_1^{-1} \hat{M}_2^{-1} \hat{\Delta} (\bm{k})
  , \\
  &\hat{M}_1  \label{eq:M1}
  =
  (\xi_{\bm{k}} - i \omega_n) \hat{1} + \hat{V}^X_{\bm{k}} + \hat{V}^O_{\bm{k}}
  , \\
  &\hat{M}_2  \label{eq:M2}
  =
  (\xi_{\bm{k}} + i \omega_n) \hat{1} + \hat{V}^X_{\bm{k}} - \hat{V}^O_{\bm{k}} .
\end{align}

\section{Gap Equation} \label{sec:gap_equation}
The transition temperature $T_c$ is determined by solving the gap equation
\begin{align}
  \Delta = - \frac{g N_0 T}{N} \sum_{\omega_n} \int d \xi_{\bm{k}} \,
  \left\langle
    \mathrm{Tr} \left[ \hat{\Delta}_{\bm{k}}^\dagger \hat{F}_0 (\bm{k}, \omega_n) \right]
  \right\rangle_{\mathrm{FS}} , \label{eq:gap_equation}
\end{align}
where $g$ is the amplitude of the attractive interaction,
and $N_0$ is the density of states at the Fermi level in the normal state.
Here, $\mathrm{Tr}$ denotes the trace taken over all the internal degrees of freedom.
In the following, we consider the gap equation for three cases:
the presence of potential X alone, 
the presence of potential O alone,
and the presence of the two potentials.

\subsection{Presence of potential X alone}
First, the effects of potential X alone on $T_c$ are clarified by 
introducing the spectral decomposition of potential X
\begin{align}
  \hat{V}^X_{\bm{k}} = \sum_l \lambda^X_l \hat{P}^X_l ,
\end{align}
where $\lambda^X_l$ is the $l$-th eigenvalue of $\hat{V}^X_{\bm{k}}$, 
and $\hat{P}^X_l$ is the projection operator satisfying the conditions
\begin{align}
  \sum_l \hat{P}^X_l = \hat{1}, \quad 
  \hat{P}^X_l \hat{P}^X_m = \delta_{l,m} \hat{P}^X_l.
\end{align}
Because the inversions of Eqs.~\eqref{eq:M1} and \eqref{eq:M2} are represented as
\begin{align}
  \hat{M}_1^{-1}
  =
  \sum_l \frac{\hat{P}^X_l}{\xi_{\bm{k}} - i \omega_n + \lambda^X_l} 
  , \quad
  \hat{M}_2^{-1}
  =
  \sum_m \frac{\hat{P}^X_m}{\xi_{\bm{k}} + i \omega_n + \lambda^X_m} ,
\end{align}
the linearized anomalous Green's function is calculated to be 
\begin{align}
  \hat{F}_0 (\bm{k}, \omega_n) 
  =
  - \sum_l \frac{\hat{P}^X_l \hat{\Delta} (\bm{k})}
                {(\xi_{\bm{k}} + \lambda^X_l)^2 + \omega_n^2} .
\end{align}
Substituting the result into the gap equation in Eq.~\eqref{eq:gap_equation}, we obtain
\begin{align}
  \frac{1}{g N_0}
  &=
  T \sum_{\omega_n} \int d \xi_{\bm{k}} \left\langle
    \frac{f(\bm{k})}{N} \mathrm{Tr} \left[
      \sum_l \frac{\hat{P}^X_l}{(\xi_{\bm{k}} + \lambda^X_l)^2 + \omega_n^2}
    \right]
  \right\rangle_{\mathrm{FS}} .
\end{align}
By changing the variables of the integration $\xi_{\bm{k}} + \lambda^X_l \to \xi_{\bm{k}}$,
the dependence of $\lambda^X_l$ is eliminated from the gap equation.
Thus, the gap equation at $T=T_c$ is given by
\begin{align}
  0 = \ln \frac{T}{T_0},
\end{align}
where $T_0$ is the transition temperature 
in the absence of both $\hat{V}^X_{\bm{k}}$ and $\hat{V}^O_{\bm{k}}$.
Therefore, the potential $V^X_{\bm{k}}$ does not change $T_c$ from $T_0$~\cite{frigeri:prl2004}.

\subsection{Presence of potential X alone}
Secondly, the effects of potential O alone on $T_c$
are examined.
The spectral decomposition
\begin{align}
  \hat{V}^O_{\bm{k}} = \sum_l \lambda^O_l \hat{P}^O_l , \label{eq:Vo_spectral_decomposition}
\end{align}
enables us to represent Eqs.~\eqref{eq:M1} and \eqref{eq:M2} as
\begin{align}
  \hat{M}_1 
  &= 
  \sum_l (\xi_{\bm{k}} - i \omega_n + \lambda^O_l) \hat{P}^O_l 
  , \\
  \hat{M}_2
  &=
  \sum_m (\xi_{\bm{k}} + i \omega_n - \lambda^O_m) \hat{P}^O_m ,
\end{align}
and the linearized anomalous Green's function as
\begin{align}
  &\hat{F}_0 (\bm{k}, \omega_n)
  =
  - \sum_l \frac{\hat{P}^O_l \hat{\Delta} (\bm{k})}
                {\xi_{\bm{k}}^2 + \omega_n^2 - (\lambda^O_l)^2 + 2 i \omega_n \lambda^O_l} .
\end{align}
By substituting this result into the gap equation in Eq.~\eqref{eq:gap_equation}, 
we obtain the linearized gap equation
\begin{align}
  0 \label{eq:gap_equation_only_O}
  &= 
  \ln \frac{T}{T_0}
  +
  2 \pi T \sum_{\omega_n > 0} \frac{1}{\omega_n} \left\langle
    f(\bm{k}) \sum_l w_l^O \frac{(\lambda^O_l)^2}{\omega_n^2 + (\lambda^O_l)^2}
  \right\rangle_{\mathrm{FS}} ,
\end{align}
where $w_l^O$ represents the weight of each eigenvalue $\lambda^O_l$, defined as
\begin{align}
  w_l^O = \frac{1}{N} \mathrm{Tr} \left[ \hat{P}^O_l \right] .
\end{align}
The result indicates that the potential $\hat{V}^O_{\bm{k}}$,
which generates odd-frequency Cooper pairs,
decreases the transition temperature $T_c$.
In fact, the suppression of $T_c$ in the presence of odd-frequency Cooper pairs 
has been confirmed in the specific models~\cite{asano:prb2015,sato:prb2024}.
Eq.~\eqref{eq:gap_equation_only_O} is a generalization of the argument by Ref.~\citen{ramires:prb2018}. 
An alternative derivation of this result is given in Appendix~\ref{appendix:another_derivation},
where we apply a series expansion to the anomalous Green's function with respect to $\hat{V}^O_{\bm{k}}$.

\subsection{Presence of the two potentials}
Finally, we evaluate the gap equation 
in the presence of $\hat{V}^X_{\bm{k}}$ and $\hat{V}^O_{\bm{k}}$.
By applying the spectral decomposition
\begin{align}
  \hat{V}_\pm  \label{eq:V_pm}
  = 
  \hat{V}^X_{\bm{k}} \pm \hat{V}^O_{\bm{k}} 
  =
  \sum_l \lambda^\pm_l \hat{P}^\pm_l ,
\end{align}
to Eqs.~\eqref{eq:M1} and \eqref{eq:M2},
the linearized anomalous Green's function is calculated to be
\begin{align}
  \hat{F}_0 (\bm{k}, \omega_n)
  =
  - \sum_{l, m}
  \frac{\hat{P}^+_l \hat{P}^-_m \hat{\Delta} (\bm{k}) }
       {(\xi_{\bm{k}} - i \omega_n + \lambda^+_l)(\xi_{\bm{k}} + i \omega_n + \lambda^-_m)} .
\end{align}
The linearized gap equation at $T = T_c$ results in
\begin{align}
  0 
  &=
  \ln \frac{T}{T_0}
  +
  2 \pi T \sum_{\omega_n > 0} \frac{1}{\omega_n} \left\langle
    f(\bm{k}) \sum_{l, m} w_{lm} \frac{\epsilon_{lm}^2}{\omega_n^2 + \epsilon_{lm}^2} 
  \right\rangle_{\mathrm{FS}} , \label{eq:gap_equation_general}
\end{align}
where
\begin{align}
  &w_{lm} = \frac{1}{N} \mathrm{Tr} \left[ \hat{P}^+_l \hat{P}^-_m \right]
  , \label{eq:w_lm} \\
  &\epsilon_{lm} = \frac{1}{2} (\lambda^+_l - \lambda^-_m) . \label{eq:e_lm}
\end{align}
To analyze the meaning of the obtained results, we consider two limiting cases:
\begin{align}
  [\hat{V}^X_{\bm{k}}, \hat{V}^O_{\bm{k}}]_- = 0, \label{eq:oxcom}\\
  [\hat{V}^X_{\bm{k}}, \hat{V}^O_{\bm{k}}]_+=0, \label{eq:oxccom}
\end{align}
with $[\hat{A}, \hat{B}]_\pm = \hat{A} \hat{B} \pm \hat{B} \hat{A}$.

For $[\hat{V}^X_{\bm{k}}, \hat{V}^O_{\bm{k}}]_- = 0$, $\hat{V}^X_{\bm{k}}$ and $\hat{V}^O_{\bm{k}}$ 
can be decomposed into the common projection operators as
\begin{align}
  \hat{V}^X_{\bm{k}}
  =
  \sum_l \lambda^X_l \hat{P}_l 
  , \quad
  \hat{V}^O_{\bm{k}}
  =
  \sum_m \lambda^O_m \hat{P}_m .
\end{align}
We find that the combined potentials $\hat{V}_\pm$ in Eq.~\eqref{eq:V_pm} becomes
\begin{align}
  \hat{V}_\pm = \sum_l (\lambda^X_l \pm \lambda^O_l) \hat{P}_l ,
\end{align}
and Eq.~\eqref{eq:w_lm} becomes
\begin{align}
  &w_{lm} 
  = 
  \frac{1}{N} \mathrm{Tr} \left[ \hat{P}_l \right] \delta_{l,m} 
  = 
  w_l^O \delta_{l,m} .
\end{align}
The resulting linearized gap equation
\begin{align}
  0 \label{eq:gap_equation_commute}
  &= 
  \ln \frac{T}{T_0}
  +
  2 \pi T \sum_{\omega_n > 0} \frac{1}{\omega_n} \left\langle
    f(\bm{k}) \sum_l w_l \frac{(\lambda^O_l)^2}{\omega_n^2 + (\lambda^O_l)^2}
  \right\rangle_{\mathrm{FS}} ,
\end{align}
is identical to that in the absence of $\hat{V}^X_{\bm{k}}$.
Therefore, the transition temperature remains unchanged 
from that in the absence of $\hat{V}^X_{\bm{k}}$.
An example of this case is a spin-singlet superconductor
in the presence of spin-orbit interactions $\bm{\alpha} \cdot \hat{\bm{\sigma}}$ 
and a Zeeman field $\mu_{\mathrm{B}} \bm{H} \cdot \hat{\bm{\sigma}}$,
where $\hat{\bm{\sigma}} = (\hat{\sigma}_x, \hat{\sigma}_y, \hat{\sigma}_z)$
are the Pauli matrices in spin space.
The spin-orbit interaction and the Zeeman field induce even- and odd-frequency pairs, respectively.
For $[\bm{\alpha}\cdot\hat{\bm{\sigma}}, \mu_{\mathrm{B}}\bm{H}\cdot\hat{\bm{\sigma}}]_- = 0$,
the gap equation is identical to that in the presence of the Zeeman field alone~\cite{sano:prb2026}.

For $[\hat{V}^X_{\bm{k}}, \hat{V}^O_{\bm{k}}]_+=0$,
the square of combined potentials is calculated as
\begin{align}
  \hat{V}_\pm^2 = (\hat{V}^X_{\bm{k}})^2 + (\hat{V}^O_{\bm{k}})^2 .
\end{align}
Using the relations
\begin{align}
  \hat{V}_+^2 \hat{P}^+_l = (\lambda^+_l)^2 \hat{P}^+_l , \quad
  \hat{P}^-_m \hat{V}_-^2  = (\lambda^-_m)^2 \hat{P}^-_m ,
\end{align}
we obtain 
\begin{align}
  \left[ (\lambda^+_l)^2 - (\lambda^-_m)^2 \right] \hat{P}^+_l \hat{P}^-_m 
  &=
  \hat{P}^+_l \left( \hat{V}_+^2 - \hat{V}_-^2 \right) \hat{P}^-_m
  =
  0 ,
\end{align}
which implies that $w_{lm}$ in Eq.~\eqref{eq:w_lm} becomes finite
only when $\lambda^-_m = \pm \lambda^+_l$.
The choice of $\lambda^-_m = \lambda^+_l$ give unphysical results of  $\epsilon_{lm} = 0$. 
At the remaining choice $\lambda^-_m = - \lambda^+_l$ with $\epsilon_{lm} = \lambda^+_l$, 
we find
\begin{align}
  \sum_{l, m} w_{lm} \frac{\epsilon_{lm}^2}{\omega_n^2 + \epsilon_{lm}^2} 
  =
  \frac{1}{N} \mathrm{Tr} \left[
    \left( \hat{V}^O_{\bm{k}} \right)^2
    \left[
      \omega_n^2 \hat{1} 
      + \left( \hat{V}^X_{\bm{k}} \right)^2 
      + \left( \hat{V}^O_{\bm{k}} \right)^2
    \right]^{-1}
  \right] .
\end{align}
The gap equation for $[\hat{V}^X_{\bm{k}}, \hat{V}^O_{\bm{k}}]_+ = 0$ reduces to
\begin{align}
  &0 
  =
  \ln \frac{T}{T_0}
  \nonumber \\
  &+ 2 \pi T \sum_{\omega_n > 0} \frac{1}{\omega_n} \left\langle
    f(\bm{k}) \sum_{l, m} \tilde{w}_{lm}
    \frac{(\lambda^O_l)^2}{\omega_n^2 + (\lambda^O_l)^2 + (\lambda^X_m)^2}
  \right\rangle_{\mathrm{FS}} , \label{eq:gap_equation_anticommute}
\end{align}
with
\begin{align}
  \tilde{w}_{lm} = \frac{1}{N} \mathrm{Tr} \left[ \hat{P}^O_l \hat{P}^X_m \right] .
\end{align}
Potential X compensates the instability due to potential O 
and recovers the transition temperature.
In Sec.~\ref{sec:discussion}, we discuss the relation between our results and 
two examples of potential-X-induced superconductivity.

\section{Anomalous Green's Function} \label{sec:series_expansion}
In the previous section, 
we discussed how the two potentials in Eq.~\eqref{eq:V_Vx_Vo} affect $T_c$
which is calculated only from the principal component in the anomalous Green's function.
In this section, we study symmetry of the induced pairing correlations by the two potentials
within the second order of the two potentials. 
Using the unperturbed Green's functions
\begin{align}
  g_0 = \left( i \omega_n - \xi_{\bm{k}} \right)^{-1} \label{eq:unperturbed_Green_function}
  , \quad
  \undertilde{g}_0 = - \left( i \omega_n + \xi_{\bm{k}} \right)^{-1} ,
\end{align}
and the series expansion $(1 - \hat{A})^{-1} = \sum_l^\infty (\hat{A})^l$,
the Green's functions in the normal state in Eqs.~\eqref{eq:GN_electron} and \eqref{eq:GN_hole} 
are represented as
\begin{align}
  &\hat{G}^{\mathrm{N}}
  =
  \sum_l^\infty g_0^{l+1} \hat{V}_{\bm{k}}^l
  , \quad
  \undertilde{\hat{G}}^{\mathrm{N}} 
  =
  \sum_m^\infty \undertilde{g}_0^{m+1} \undertilde{\hat{V}}_{\bm{k}}^m .
\end{align}
By substituting these expansions into Eq.~\eqref{eq:F0},
the linearized anomalous Green's function is given by
\begin{align}
  \hat{F}_0 (\bm{k}, \omega_n) \label{eq:F0_2}
  =
  - \Delta \sum_{l, m = 0}^{\infty} \hat{f}_{l,m}
  , \\
  \hat{f}_{l,m}
  =
  \frac{1}{z^{l+m+1}}\, 
  g_0^{-m} \undertilde{g}_0^{-l} \, 
  \hat{V}_{\bm{k}}^l \, \hat{\Delta}_{\bm{k}} \, \undertilde{\hat{V}}_{\bm{k}}^m ,
\end{align}
with $z = (g_0 \undertilde{g}_0)^{-1} = \xi_{\bm{k}}^2 + \omega_n^2$.
We provide the results of $\hat{f}^{(n)} \equiv \sum_{l+m=n} \hat{f}_{l,m}$ 
the $n$-th order expansion up to $n\leq 2$.

At $n=0$, the anomalous Green's function of the lowest-order expansion 
\begin{align}
  \hat{f}^{(0)} = \frac{1}{z} \hat{\Delta}_{\bm{k}},
\end{align}
includes only the principal component which is linked to the pair potential 
through the gap equation in Eq.~\eqref{eq:gap_equation}.
The first order coefficient $\hat{f}^{(1)}$ has two components
\begin{align}
  \hat{f}^{(1)} \label{eq:f_1}
  =
  - \frac{1}{z^2} \left( \xi_{\bm{k}} \hat{f}_X + i \omega_n \hat{f}_O \right) ,
\end{align}
with
\begin{align}
  \hat{f}_X  \label{eq:f_X}
  = 
  \hat{V}_{\bm{k}} \hat{\Delta}_{\bm{k}} + \hat{\Delta}_{\bm{k}} \undertilde{\hat{V}}_{\bm{k}}
  =  
  \hat{V}^X_{\bm{k}} \hat{\Delta}_{\bm{k}} 
  + 
  \hat{\Delta}_{\bm{k}} \undertilde{\hat{V}}^X_{\bm{k}}
  =
  2 \hat{V}^X_{\bm{k}} \hat{\Delta}_{\bm{k}}
  , \\
  \hat{f}_O  \label{eq:f_O}
  =
  \hat{V}_{\bm{k}} \hat{\Delta}_{\bm{k}} - \hat{\Delta}_{\bm{k}} \undertilde{\hat{V}}_{\bm{k}}
  =
  \hat{V}^O_{\bm{k}} \hat{\Delta}_{\bm{k}} 
  - 
  \hat{\Delta}_{\bm{k}} \undertilde{\hat{V}}^O_{\bm{k}}
  =
  2 \hat{V}^O_{\bm{k}} \hat{\Delta}_{\bm{k}} .
\end{align}
The first term of Eq.~\eqref{eq:f_1} $\hat{f}_X$ 
indicates that potential X induces even-frequency Cooper pairs,
while the second term $\hat{f}_O$ indicates that potential O induces odd-frequency Cooper pairs.
The gap equation is determined solely by the principal component,
which has the same symmetry structure as that of the pair potential.
Thus, such odd-order coefficients do not contribute to the gap equation.
However, the results show that potential O induces odd-frequency pairing correlation
and decreases $T_c$ simultaneously.
Therefore, we conclude that the appearance of odd-frequency Cooper pairs decreases $T_c$.

The second-order coefficient $\hat{f}^{(2)}$ is calculated as
\begin{align}
  \hat{f}^{(2)}
  &=
  \frac{1}{4 z^3} \bigg[
    (3 \xi_{\bm{k}}^2 - \omega_n^2)
    \left[ \hat{V}_{\bm{k}}, \hat{f}_X \right]_+^*
    + 
    (\xi_{\bm{k}}^2 - 3 \omega_n^2)
    \left[ \hat{V}_{\bm{k}}, \hat{f}_O \right]_-^*
    \nonumber \\
    &\qquad +
    4 i \omega_n \xi_{\bm{k}} 
    \left[ \hat{V}_{\bm{k}}, \hat{f}_O \right]_+^*
  \bigg] 
  , \label{eq:f_2_1} 
\end{align}
where we define 
$[\hat{V}_{\bm{k}}, \hat{f}]_\pm^* \equiv \hat{V}_{\bm{k}} \hat{f} \pm \hat{f} \undertilde{\hat{V}}_{\bm{k}}$.
The first (second) term of Eq.~\eqref{eq:f_2_1} originates from the first (second) term of Eq.~\eqref{eq:f_1}.
Furthermore, the interplay between the potential $\hat{V}_{\bm{k}}$ and $\hat{f}_O$
generates the odd-frequency component as the third term of Eq.~\eqref{eq:f_2_1}.
After small algebra, we reach at 
  \begin{align}
  \hat{f}^{(2)}
  &=
  \frac{1}{z^3} \Big[
    (3 \xi_{\bm{k}}^2 - \omega_n^2) \left( \hat{V}^X_{\bm{k}} \right)^2
    +
    (\xi_{\bm{k}}^2 - 3 \omega_n^2) \left( \hat{V}^O_{\bm{k}} \right)^2
    \nonumber \\ &\quad
    - z \left[ \hat{V}^X_{\bm{k}}, \hat{V}^O_{\bm{k}} \right]_- 
    + 2 i \omega_n \xi_{\bm{k}} \left[ \hat{V}^X_{\bm{k}}, \hat{V}^O_{\bm{k}} \right]_+
  \Big] \hat{\Delta}_{\bm{k}} , \label{eq:f_2_2}
\end{align}
The first (second) term are induced solely by potential X (O).  
The interplay between the two potentials induces two terms at the last line.
One is an even-frequency component and the other is an odd-frequency component.
%
Although the induced even-frequency component does not contribute 
to the gap equation at second order,
its contribution is turn out to be positive for $T_c$ at the fourth order as discussed later.
The first two terms in Eq.~\eqref{eq:f_2_1} contribute to the principal component as
\begin{align}
  I^{(2)} 
  = 
  \int d \xi_{\bm{k}} \, 
  \mathrm{Tr} \left[ \hat{\Delta}_{\bm{k}}^\dagger \hat{f}^{(2)} \right].
\end{align}
By using the relations
\begin{align}
  &\mathrm{Tr} \left[ 
    \hat{\Delta}_{\bm{k}}^\dagger  
    \left[ \hat{V}_{\bm{k}}, \hat{f}_X \right]_+^*
  \right]
  =
  \mathrm{Tr} \left[ \left(\hat{f}_X\right)^\dagger \hat{f}_X \right]
  , \\
  &\mathrm{Tr} \left[
    \hat{\Delta}_{\bm{k}}^\dagger 
    \left[ \hat{V}_{\bm{k}}, \hat{f}_O \right]_-^*
  \right]
  =
  \mathrm{Tr} \left[ \left(\hat{f}_O\right)^\dagger \hat{f}_O \right] ,
\end{align}
with
\begin{align}
  \hat{f}_X^\dagger 
  = 
  \hat{\Delta}_{\bm{k}}^\dagger \hat{V}^X_{\bm{k}}
  +
  \undertilde{\hat{V}}^X_{\bm{k}} \hat{\Delta}_{\bm{k}}^\dagger
  , \quad
  \hat{f}_O^\dagger
  =
  \hat{\Delta}_{\bm{k}}^\dagger \hat{V}^O_{\bm{k}}
  -
  \undertilde{\hat{V}}^O_{\bm{k}} \hat{\Delta}_{\bm{k}}^\dagger ,
\end{align}
$I^{(2)}$ becomes 
\begin{align}
  I^{(2)}
  =
  - \frac{\pi}{4 |\omega_n|^3} 
  \mathrm{Tr} \left[ \left(\hat{f}_O\right)^\dagger \hat{f}_O \right] 
  =
  - \frac{\pi}{|\omega_n|^3} f(\bm{k}) 
  \mathrm{Tr} \left[ \left( \hat{V}^O_{\bm{k}} \right)^2 \right] .
\end{align}
The contribution from $\hat{f}_X$ vanishes after integrating over $\xi_{\bm{k}}$.
The results agree with the $n'=1$ term in Eq.~\eqref{eq:int_S_appendix} of Appendix~\ref{appendix:another_derivation}, 
where we derive the exact expression of the linearized 
anomalous Green's function in the presence of $\hat{V}^O_{\bm{k}}$ at $\hat{V}^X_{\bm{k}}=0$.
This agreement indicates that 
odd-frequency Cooper pairs suppress the transition temperature $T_c$.
The results of the third-order coefficients are given only in Appendix~\ref{appendix:3rd_order_coefficient}
because they do not contribute to the gap equation.

Finally, we examine the fourth-order coefficient $\hat{f}^{(4)}$.
Because the expression of all the $\hat{f}^{(4)}$ is very complicated,
we extract only the parts which contribute to the gap equation
\begin{align}
  I^{(4)} \label{eq:I4}
  =&
  \int d \xi_{\bm{k}} \, \mathrm{Tr} \left[ \hat{\Delta}_{\bm{k}}^\dagger \hat{f}^{(4)} \right] 
  =
  \frac{\pi}{16 |\omega_n|^5} 
  \mathrm{Tr} \left[ \left( \hat{f}_{OO} \right)^\dagger \hat{f}_{OO} \right]
  , \\
  \hat{f}_{OO} =&   \Big[ \hat{V}^O_{\bm{k}}, \hat{f}_O \Big]_-^*
  +
  \Big[ \hat{V}^X_{\bm{k}}, \hat{f}_O \Big]_-^* , \\
  =&4 \left( \hat{V}^O_{\bm{k}} \right)^2 \hat{\Delta}_{\bm{k}} +
   \Big[ \Big[ \hat{V}^X_{\bm{k}}, \hat{V}^O_{\bm{k}} \Big]_-, \hat{\Delta}_{\bm{k}} \Big]_-^*. 
   \label{eq:f_oo}
\end{align}
The first term in Eq.~\eqref{eq:f_oo} is 
a higher-order correction stemming solely from potential O.
By summing up all the higher-order corrections as shown in Eq.~\eqref{eq:int_S_appendix}, 
we find that potential O decreases $T_c$.
The second term in Eq.~\eqref{eq:f_oo} represents the interplay between potentials O and X,
which remains finite for $[\hat{V}^X_{\bm{k}}, \hat{V}^O_{\bm{k}}]_- \neq 0$.
Importantly, the second term increases $T_c$ because potential X converts 
the first-order odd-frequency pairing correlation $\hat{f}_O$ 
into an additional even-frequency correlation.
In particular, 
when potentials X and O anticommute ($[\hat{V}^X_{\bm{k}}, \hat{V}^O_{\bm{k}}]_+ = 0$), 
the commutator $[\hat{V}^X_{\bm{k}}, \hat{V}^O_{\bm{k}}]_- = 2 \hat{V}^X_{\bm{k}} \hat{V}^O_{\bm{k}}$ 
reaches its maximum amplitude.
Therefore, the interplay stabilizes the superconducting state 
that was destabilized by potential O alone.
As a consequence, the interplay explains the mechanism of 
potential-X-induced superconductivity as discussed in Sec.~\ref{sec:discussion}.

\section{Superfluid Weight} \label{sec:superfluid_weight}
We discuss the contribution of odd-frequency Cooper pairs 
to the superfluid weight defined as~\cite{AGD}
\begin{align}
  &Q = Q_{G} + Q_{F} 
  , \\
  &Q_G 
  =
  \frac{1}{2} T \sum_{\omega_n} \int d \xi_{\bm{k}} \, \mathrm{Tr} \left[
    \hat{G} \hat{G} - \hat{G}^{\mathrm{N}} \hat{G}^{\mathrm{N}}
  \right]_{(\bm{k}, \omega_n)}
  , \label{eq:Q_G} \\
  &Q_F
  =
  \frac{1}{2} T \sum_{\omega_n} \int d \xi_{\bm{k}} \, 
  \mathrm{Tr} \left[ - \undertilde{\hat{F}} \hat{F} \right]_{(\bm{k}, \omega_n)} ,
\end{align}
where $\hat{G}$ and $\hat{F}$ are obtained 
by solving the Gor'kov equation in Eq.~\eqref{eq:Gorkov_equation}.
First, we show the equality of the two contributions ($Q_G = Q_F$).
Using the identity $\check{G} \check{G}^{-1} = \check{1}$, where
\begin{align}
  \check{G} 
  =
  \begin{bmatrix}
    \hat{G} & \hat{F} \\
    - \undertilde{\hat{F}} & - \undertilde{\hat{G}}
  \end{bmatrix} ,
\end{align}
we obtain
\begin{align}
  \frac{\partial \check{G}}{\partial \xi_{\bm{k}}} \check{G}^{-1}
  +
  \check{G} \frac{\partial \check{G}^{-1}}{\partial \xi_{\bm{k}}}
  = 
  0 .
\end{align}
Since
\begin{align}
  \frac{\partial \check{G}^{-1}}{\partial \xi_{\bm{k}}}
  &=
  \frac{\partial}{\partial \xi_{\bm{k}}}
  \begin{bmatrix}
    (i \omega_n - \xi_{\bm{k}}) \hat{1} - \hat{V}_{\bm{k}} & - \hat{\Delta} (\bm{k}) \\
    \undertilde{\hat{\Delta}} (\bm{k}) & (i \omega_n + \xi_{\bm{k}}) \hat{1} + \undertilde{\hat{V}}_{\bm{k}}
  \end{bmatrix}
  , \nonumber \\
  &=
  \begin{bmatrix}
    - \hat{1} & \hat{0} \\
    \hat{0} & \hat{1} 
  \end{bmatrix} ,
\end{align}
the derivative is expressed as
\begin{align}
  \frac{\partial \check{G}}{\partial \xi_{\bm{k}}}
  =
  \begin{bmatrix}
    \hat{G} \hat{G} + \hat{F} \undertilde{\hat{F}} &
    \hat{G} \hat{F} + \hat{F} \undertilde{\hat{G}} \\
    - \undertilde{\hat{F}} \hat{G} - \undertilde{\hat{G}} \undertilde{\hat{F}} &
    - \undertilde{\hat{F}} \hat{F} - \undertilde{\hat{G}} \undertilde{\hat{G}}
  \end{bmatrix} , \label{eq:derivative_G}
\end{align}
and that in the normal state is given as
\begin{align}
  \frac{\partial \check{G}^{\mathrm{N}}}{\partial \xi_{\bm{k}}}
  =
  \begin{bmatrix}
    \hat{G}^{\mathrm{N}} \hat{G}^{\mathrm{N}} &
    \hat{0} \\
    \hat{0} &
    - \undertilde{\hat{G}}^{\mathrm{N}} \undertilde{\hat{G}}^{\mathrm{N}}
  \end{bmatrix} . \label{eq:derivative_GN}
\end{align}
The subtraction of Eqs.~\eqref{eq:derivative_G} and \eqref{eq:derivative_GN}
gives the relation
\begin{align}
  \hat{G} \hat{G} - \hat{G}^{\mathrm{N}} \hat{G}^{\mathrm{N}}
  =
  \frac{\partial}{\partial \xi_{\bm{k}}} 
  \left( \hat{G} - \hat{G}^{\mathrm{N}} \right)
  -
  \hat{F} \undertilde{\hat{F}} .
\end{align}
As a result, $Q_G$ in Eq.~\eqref{eq:Q_G} becomes
\begin{align}
  Q_G
  &=
  \frac{1}{2} T \sum_{\omega_n} \int_{- \infty}^{\infty} d \xi_{\bm{k}} \, \mathrm{Tr} \left[
    \frac{\partial}{\partial \xi_{\bm{k}}} \left( \hat{G} - \hat{G}^{\mathrm{N}} \right)
    - 
    \hat{F} \undertilde{\hat{F}}
  \right]
  , \nonumber \\
  &=
  \frac{1}{2} T \sum_{\omega_n} \int_{- \infty}^{\infty} d \xi_{\bm{k}} \, 
  \mathrm{Tr} \left[ - \undertilde{\hat{F}} \hat{F} \right] 
  , \\
  &= Q_F .
\end{align}
Therefore, the superfluid weight is expressed 
solely by the anomalous Green's function $\hat{F}$ as
\begin{align}
  Q = 2 Q_F .
\end{align}

Next, we decompose the anomalous Green's function 
into even-frequency and odd-frequency components as
\begin{align}
  &\hat{F} (\bm{k}, \omega_n)
  =
  \hat{F}^{\mathrm{even}} (\bm{k}, \omega_n) 
  +
  \hat{F}^{\mathrm{odd}} (\bm{k}, \omega_n) 
  , \\
  &\hat{F}^{\mathrm{even}/\mathrm{odd}} (\bm{k}, \omega_n)
  =
  \frac{1}{2} \left[ \hat{F} (\bm{k}, \omega_n) \pm \hat{F} (\bm{k}, - \omega_n) \right] .
\end{align}
The anomalous Green's function satisfies
$\hat{F}^{\mathrm{T}} (- \bm{k}, - \omega_n) = - \hat{F} (\bm{k}, \omega_n)$
because of the Fermi-Dirac statistics of electrons.
As the particle-hole conjugation can be replaced as
\begin{align}
  \undertilde{\hat{F}} (\bm{k}, \omega_n)
  &=
  \hat{F}^* (- \bm{k}, \omega_n)
  =
  - \hat{F}^\dagger (\bm{k}, - \omega_n)
  , \\
  &=
  - \left[ \hat{F}^{\mathrm{even}} (\bm{k}, \omega_n) \right]^\dagger
  + \left[ \hat{F}^{\mathrm{odd}} (\bm{k}, \omega_n) \right]^\dagger , \label{eq:F_tilde_even_odd}
\end{align}
we reach at
\begin{align}
  Q
  &= 
  T \sum_{\omega_n} \int d \xi_{\bm{k}} \, \mathrm{Tr} \left[
      \left( \hat{F}^{\mathrm{even}} \right)^\dagger \hat{F}^{\mathrm{even}}
      -
      \left( \hat{F}^{\mathrm{odd}} \right)^\dagger \hat{F}^{\mathrm{odd}}
  \right]_{(\bm{k}, \omega_n)} , \label{eq:Q}
\end{align}
where the cross terms between $\hat{F}^{\mathrm{even}}$ and $\hat{F}^{\mathrm{odd}}$ 
vanish upon summation over $\omega_n$.
Since $\mathrm{Tr} [ \hat{A}^\dagger \hat{A} ] \geq 0$ holds for any matrix $\hat{A}$,
the first term in Eq.~\eqref{eq:Q} is always non-negative, 
whereas the second term is always non-positive.
Therefore, even-frequency Cooper pairs enhance the superfluid weight, 
while induced odd-frequency Cooper pairs always suppress it.

\section{Discussion} \label{sec:discussion}
In previous studies, we proposed a model that exhibits
Zeeman-field-induced superconductivity\cite{sano:arXiv2602,tabata:arXiv2611},
which occurs when the three vectors in spin space are perpendicular to each other
($\bm{H}\perp\bm{d},\,\bm{\alpha}\perp\bm{d},\,\bm{H}\perp\bm{\alpha}$),
where $\bm{H}$ is the Zeeman field, $\bm{\alpha}$ is the spin-orbit interaction,
and $\bm{d}$ is the $\bm{d}$-vector that describes the spin structure of the pair potential.
The first condition ($\bm{H}\perp\bm{d}$) indicates that
the Zeeman potential $\mu_{\mathrm{B}} \bm{H} \cdot \hat{\bm{\sigma}}$ acts as potential X,
while the second condition ($\bm{\alpha} \perp \bm{d}$) indicates that
the spin-orbit interaction $\bm{\alpha} \cdot \hat{\bm{\sigma}}$ acts as potential O.
Here, $\hat{\bm{\sigma}} = (\hat{\sigma}_x,\, \hat{\sigma}_y,\, \hat{\sigma}_z)$
are the Pauli matrices in spin space.
The last condition ($\bm{H}\perp\bm{\alpha}$) 
determines commutation relations of the two potentials
\begin{align}
&  \left[ 
    \mu_{\mathrm{B}} \bm{H} \cdot \hat{\bm{\sigma}},
    \bm{\alpha} \cdot \hat{\bm{\sigma}}
  \right]_+
  = 0, \\
&   \left[ 
    \mu_{\mathrm{B}} \bm{H} \cdot \hat{\bm{\sigma}},
    \bm{\alpha} \cdot \hat{\bm{\sigma}}
  \right]_-
  \neq 0.
\end{align}
As shown in the second term in Eq.~\eqref{eq:f_oo}, the interplay between the spin-orbit interaction and
 the Zeeman field causes Zeeman-field-induced superconductivity.
%
Substituting $\lambda^X = \mu_{\mathrm{B}} H$ and $\lambda^O = \alpha$ 
with $H = |\bm{H}|$ and $\alpha = |\bm{\alpha}|$ into Eq.~\eqref{eq:gap_equation_anticommute},
we obtain the gap equation as
\begin{align}
  0 
  = 
  \ln \frac{T}{T_0} 
  +
  2 \pi T \sum_{\omega_n > 0} \frac{1}{\omega_n} 
  \frac{\alpha^2}{\omega_n^2 + \alpha^2 + (\mu_{\mathrm{B}} H)^2} ,
\end{align}
which reproduces the equation obtained in the previous studies\cite{sano:arXiv2602,tabata:arXiv2611}.

We found the same mathematical structure in a model that explains pressure-induced superconductivity
 in a bilayer metal~\cite{sano:arXiv2610}.
 Two electrons at the different layers form the spin-singlet $s$-wave 
pair potential $s$-wave $\Delta (i \hat{\sigma}_y) \hat{\rho}_x$,
where $\hat{\bm{\rho}} = (\hat{\rho}_x, \hat{\rho}_y, \hat{\rho}_z)$ are the Pauli matrices in layer space.
The interlayer hybridization $t_\perp \hat{\sigma}_0 \, \hat{\rho}_x$
acts as potential X and the spin-orbit interaction $\bm{\alpha_k} \cdot \hat{\bm{\sigma}}\hat{\rho}_z$
due to local inversion symmetry breaking acts as potential O.
These two potentials naturally satisfy the anticommutation relation
\begin{align}
  \left[ t_\perp \hat{\sigma}_0 \hat{\rho}_x , \bm{\alpha_k} \cdot \hat{\bm{\sigma}} \hat{\rho}_z \right]_+ = 0.
\end{align}
Substituting $\lambda^X = t_\perp$ and $\lambda^O = \alpha$
into Eq.~\eqref{eq:gap_equation_anticommute}, we obtain
\begin{align}
  0 = \ln \frac{T}{T_0}
  +
  2 \pi T \sum_{\omega_n > 0} \frac{1}{\omega_n}
  \frac{\alpha^2}{\omega_n^2 + \alpha^2 + t_\perp^2} ,
\end{align}
where $\alpha$ denotes the amplitude of the spin-orbit interaction. 
The results are identical to the gap equation in the previous study\cite{sano:arXiv2610}.
If the external pressure increases $t_\perp$, 
$T_c$ increases with increasing the external pressure. 
This explains a possible mechanism for pressure-induced superconductivity.

In this paper, we have assumed that the pair potential has only one component.
Here, we briefly discuss an effect of multi-component pair potential.
An example can be given by 
\begin{align}
\bm{d}=&d_x \bm{e}_x + d_z \bm{e}_z, \;
\bm{\alpha} = \alpha_x \bm{e}_x + \alpha_y \bm{e}_y,\;
\bm{H} = H_z \bm{e}_z.\label{eq:rs}
\end{align}
As we discussed above, the combination $(d_x, \alpha_y, H_z)$ explains the ZFIS.
Even If $d_z$ component is stable at $H_z=0$, the large Zeeman field suppresses $d_z$.
 Therefore, the set of the three potentials in Eq.~\eqref{eq:rs} explains 
 the reentrant superconductivity in Zeeman fields~\cite{sano:arXiv2602}.
Thus, the phase diagram of a multi-component superconductor would 
be richer than that of a single-component superconductor.

\section{Conclusion} \label{sec:conclusion}
We have studied the relation between frequency symmetry of Cooper pairs 
and the thermodynamic stability of the superconducting state.
When an electron has extra internal degrees of freedom such as spin, orbital and sublattice,
potentials in superconductor have matrix structures depending on such internal degree of freedom.
By solving the Gor'kov equation for a general Bogoliubov-de Gennes Hamiltonian
of a uniform single-component unitary superconducting state,
we derive the linearized gap equation that determines the transition temperature. 
The potential is generally decomposed into two components:
potential X which induces even-frequency Cooper pairs from the pair potential,
and potential O which induces odd-frequency Cooper pairs.
In the absence of potential X, potential O always suppresses the transition temperature.
In this way, we prove that odd-frequency Cooper pairs induced by potential O make the 
superconducting state thermodynamically unstable.
In the presence of the two potentials X and O,
the instability derived from potential O is removed by potential X
when the two potentials do not commute to each other.
The mathematical relationship explains the mechanism of potential-X-induced superconductivity
such as Zeeman-field-induced and pressure-induced superconductivity.

It has been widely accepted that induced odd-frequency Cooper pairs decrease the superfluid weight 
and modify the electromagnetic properties of a superconductor.
This paper proves a direct relation between the presence of induced odd-frequency Cooper pairs and 
the thermodynamic instability of superconducting states.

\section*{Acknowledgments}
T.S. is supported by JST SPRING, Grant No. JPMJSP2119.
Y.A. is supported by a Grant-in-Aid for Scientific Research (JSPS KAKENHI Grant No. JP26K0692).

\appendix
\section{Decomposition of the Potential} \label{appendix:potential}
In this appendix, we show that the potential $\hat{V}_{\bm{k}}$ 
is generally decomposed as in Eq.~\eqref{eq:V_Vx_Vo}.
First, we define two potentials as
\begin{align}
  \hat{V}^X_{\bm{k}} 
  &\equiv
  \frac{1}{2} \left(
    \hat{V}_{\bm{k}} 
    + 
    \hat{\Delta}_{\bm{k}} 
    \undertilde{\hat{V}}_{\bm{k}}
    \hat{\Delta}_{\bm{k}}^{-1}
  \right)
  , \label{eq:def_Vx} \\
  \hat{V}^O_{\bm{k}}
  &\equiv
  \frac{1}{2} \left(
    \hat{V}_{\bm{k}}
    -
    \hat{\Delta}_{\bm{k}} 
    \undertilde{\hat{V}}_{\bm{k}}
    \hat{\Delta}_{\bm{k}}^{-1}
  \right)
  . \label{eq:def_Vo}
\end{align}
Adding these equations yields Eq.~\eqref{eq:V_Vx_Vo}.
We now show that these potentials satisfy the relations given in Eqs.~\eqref{eq:vx1}--\eqref{eq:vo2}.
For $\hat{V}^X_{\bm{k}}$, 
multiplying Eq.~\eqref{eq:def_Vx} by $\hat{\Delta}_{\bm{k}}$ from the right, we obtain
\begin{align}
  \hat{V}^X_{\bm{k}} \hat{\Delta}_{\bm{k}} \label{eq:Vx_Delta}
  &=
  \frac{1}{2} \left(
    \hat{V}_{\bm{k}} \hat{\Delta}_{\bm{k}}
    +
    \hat{\Delta}_{\bm{k}} \undertilde{\hat{V}}_{\bm{k}}
  \right) .
\end{align}
Multiplying the particle-hole conjugate of Eq.~\eqref{eq:def_Vx} by $\hat{\Delta}_{\bm{k}}$ from the left, we also obtain
\begin{align}
  \hat{\Delta}_{\bm{k}} \undertilde{\hat{V}}^X_{\bm{k}} \label{eq:Delta_Vx_1}
  =
  \frac{1}{2} \left(
    \hat{\Delta}_{\bm{k}} \undertilde{\hat{V}}_{\bm{k}}
    +
    \hat{\Delta}_{\bm{k}}
    \undertilde{\hat{\Delta}}_{\bm{k}} \hat{V}_{\bm{k}} \undertilde{\hat{\Delta}}_{\bm{k}}^{-1}
  \right) . 
\end{align}
Due to Fermi-Dirac statistics, 
the pair potential $\hat{\Delta} (\bm{k})$ must satisfy 
the antisymmetric relation under exchanging electrons as
\begin{align}
  \hat{\Delta}_{- \bm{k}}^{\mathrm{T}}
  =
- \hat{\Delta}_{\bm{k}} ,
\end{align}
where $\hat{A}^{\mathrm{T}}$ denotes the transpose of matrix $\hat{A}$.
Using this relation and Eq.~\eqref{eq:Delta_fk}, 
we obtain the particle-hole conjugate of the pair potential and its inverse as
\begin{align}
  &\undertilde{\hat{\Delta}}_{\bm{k}}
  =
  \hat{\Delta}_{-\bm{k}}^*
  =
  \left[ \hat{\Delta}_{- \bm{k}}^{\mathrm{T}} \right]^\dagger
  =
- \hat{\Delta}_{\bm{k}}^\dagger
  =
- f (\bm{k}) \hat{\Delta}_{\bm{k}}^{-1}
  , \\
  &\undertilde{\hat{\Delta}}_{\bm{k}}^{-1}
  =
  \left( \hat{\Delta}_{- \bm{k}}^* \right)^{-1}
  =
- \frac{1}{f(\bm{k})} \hat{\Delta}_{\bm{k}} .
\end{align}
Substituting these relations into Eq.~\eqref{eq:Delta_Vx_1} yields
\begin{align}
  \hat{\Delta}_{\bm{k}} \undertilde{\hat{V}}^X_{\bm{k}} \label{eq:Delta_Vx_2}
  =
  \frac{1}{2} \left(
    \hat{\Delta}_{\bm{k}} \undertilde{\hat{V}}_{\bm{k}}
    +
    \hat{V}_{\bm{k}} \hat{\Delta}_{\bm{k}}
  \right) .
\end{align}
Comparing Eqs.~\eqref{eq:Vx_Delta} and \eqref{eq:Delta_Vx_2}, we find Eq.~\eqref{eq:vx2}.
Using Eq.~\eqref{eq:vx2}, we can also confirm Eq.~\eqref{eq:vx1} for $\hat{V}^X_{\bm{k}} \neq 0$.
Similarly, for $\hat{V}^O_{\bm{k}}$, 
multiplying Eq.~\eqref{eq:def_Vo} by $\hat{\Delta}_{\bm{k}}$ from the right,
we obtain
\begin{align}
  \hat{V}^O_{\bm{k}} \hat{\Delta}_{\bm{k}} \label{eq:Vo_Delta}
  =
  \frac{1}{2} \left(
    \hat{V}_{\bm{k}} \hat{\Delta}_{\bm{k}}
    -
    \hat{\Delta}_{\bm{k}} \undertilde{\hat{V}}_{\bm{k}}
  \right) .
\end{align}
Multiplying the particle-hole conjugate of Eq.~\eqref{eq:def_Vo} by $\hat{\Delta}_{\bm{k}}$ from the left, we also obtain
\begin{align}
  \hat{\Delta}_{\bm{k}} \undertilde{\hat{V}}^O_{\bm{k}} \label{eq:Delta_Vo}
  &=
  \frac{1}{2} \left(
    \hat{\Delta}_{\bm{k}} \undertilde{\hat{V}}_{\bm{k}}
    -
    \hat{V}_{\bm{k}} \hat{\Delta}_{\bm{k}}
  \right) .
\end{align}
Adding Eqs.~\eqref{eq:Vo_Delta} and \eqref{eq:Delta_Vo}, we arrive at Eq.~\eqref{eq:vo1}.
Furthermore, we obtain Eq.~\eqref{eq:vo2} for $\hat{V}^O_{\bm{k}} \neq 0$.

\section{Alternative Derivation} \label{appendix:another_derivation}
In this appendix, we present an alternative derivation
showing that potential O suppresses the transition temperature $T_c$.
Using the relation in Eq.~\eqref{eq:vo1},
we can rewrite the linearized anomalous Green's function in Eq.~\eqref{eq:F0_2} as
\begin{align}
  \hat{F}_0 (\bm{k}, \omega_n) 
  = 
- \sum_{n=0}^\infty 
  \left( \hat{V}^O_{\bm{k}} \right)^n g_0^{n+1} \undertilde{g}_0
  \sum_{m=0}^n \left( - \frac{\undertilde{g}_0}{g_0} \right)^m \hat{\Delta} (\bm{k}).
\end{align}
Since $\mathrm{Tr} [\cdots]$ becomes finite only for even $n = 2n'$, the gap equation is given by 
\begin{align}
  \frac{1}{g N_0} \label{eq:gap_equation_appendix_C}
  &= 
  T \sum_{\omega_n} \bigg\langle 
    \frac{f(\bm{k})}{N} \mathrm{Tr} \left[ \int d \xi_{\bm{k}} \, \hat{S}(\xi_{\bm{k}}) \right]
  \bigg\rangle_{\mathrm{FS}}
  , \\
  \hat{S}(\xi_{\bm{k}})
  &=
  \sum_{n'=0}^\infty \left( \hat{V}^O_{\bm{k}} \right)^{2n'} g_0^{2n'+1} \undertilde{g}_0 
  \sum_{m=0}^{2n'} \left( - \frac{\undertilde{g}_0}{g_0} \right)^{m} .
\end{align}
Performing the summation over $m$, we obtain $\hat{S}(\xi_{\bm{k}})$ as
\begin{align}
  \hat{S}(\xi_{\bm{k}})
  =
  \sum_{n'=0}^\infty \left( \hat{V}^O_{\bm{k}} \right)^{2n'}
  \frac{1}{2 \xi_{\bm{k}}} \left[
    \frac{1}{(\xi_{\bm{k}} - i \omega_n)^{2n'+1}}
    +
    \frac{1}{(\xi_{\bm{k}} + i \omega_n)^{2n'+1}}
  \right] .
\end{align}
Integrating with respect to $\xi_{\bm{k}}$, we find
\begin{align}
  \int d \xi_{\bm{k}} \, \hat{S} (\xi_{\bm{k}}) \label{eq:int_S_appendix}
  &=
  \frac{\pi}{|\omega_n|}
  \sum_{n'=0}^\infty 
  \left[ - \frac{\left(\hat{V}^O_{\bm{k}}\right)^2}{\omega_n^2} \right]^{n'}
  , \\
  &=
  \frac{\pi}{|\omega_n|}
  \omega_n^2 \left[ \omega_n^2 \hat{1} + \left(\hat{V}^O_{\bm{k}}\right)^2 \right]^{-1} .
\end{align}
Substituting this expression into the gap equation in Eq.~\eqref{eq:gap_equation_appendix_C}
and using the spectral decomposition in Eq.~\eqref{eq:Vo_spectral_decomposition}, 
we obtain the same gap equation as Eq.~\eqref{eq:gap_equation_only_O}.

\section{Third-Order Coefficient} \label{appendix:3rd_order_coefficient}
The third-order coefficient $\hat{f}^{(3)}$ is calculated as
\begin{align}
  &\hat{f}^{(3)} \nonumber \\
  &=
  \frac{1}{z^4} \Bigg\{
    \frac{1}{2} i \omega_n^3 \left(
      \Big[ \hat{V}_{\bm{k}}, \Big[ \hat{V}_{\bm{k}}, \hat{f}_O \Big]_+^* \Big]_+^*
      +
      \Big[ \hat{V}_{\bm{k}}, \Big[ \hat{V}_{\bm{k}}, \hat{f}_O \Big]_-^* \Big]_-^*
    \right)
    \nonumber \\
    &\quad
- i \omega_n \xi_{\bm{k}}^2 \bigg[
      \Big[ \hat{V}_{\bm{k}}, \Big[ \hat{V}_{\bm{k}}, \hat{f}_X \Big]_-^* \Big]_+^*
      \nonumber \\
      &\qquad\qquad
      +
      \frac{1}{2} \left(
        \Big[ \hat{V}_{\bm{k}}, \Big[ \hat{V}_{\bm{k}}, \hat{f}_O \Big]_+^* \Big]_+^*
        +
        \Big[ \hat{V}_{\bm{k}}, \Big[ \hat{V}_{\bm{k}}, \hat{f}_O \Big]_-^* \Big]_-^*
      \right)
    \bigg]
    \nonumber \\
    &\quad
    + \omega_n^2 \xi_{\bm{k}} \bigg[
      \Big[ \hat{V}_{\bm{k}}, \Big[ \hat{V}_{\bm{k}}, \hat{f}_O \Big]_-^* \Big]_+^*
      \nonumber \\
      &\qquad\qquad
      +
      \frac{1}{2} \left(
        \Big[ \hat{V}_{\bm{k}}, \Big[ \hat{V}_{\bm{k}}, \hat{f}_X \Big]_+^* \Big]_+^*
        +
        \Big[ \hat{V}_{\bm{k}}, \Big[ \hat{V}_{\bm{k}}, \hat{f}_X \Big]_-^* \Big]_-^*
      \right)
    \bigg]
    \nonumber \\
    &\quad
- \frac{1}{2} \xi_{\bm{k}}^3 \left(
      \Big[ \hat{V}_{\bm{k}}, \Big[ \hat{V}_{\bm{k}}, \hat{f}_X \Big]_+^* \Big]_+^*
      +
      \Big[ \hat{V}_{\bm{k}}, \Big[ \hat{V}_{\bm{k}}, \hat{f}_X \Big]_-^* \Big]_-^*
    \right)
  \Bigg\} .
\end{align}
Since all terms in $\hat{f}^{(3)}$ are odd functions of either $\omega_n$ or $\xi_{\bm{k}}$,
they do not contribute to the gap equation.

\bibliography{list_ref}

@book{AGD,
  title = {{Methods of Quantum Field Theory in Statistical Physics}},
  author = {Abrikosov, A. A.  and Gor{\textquoteright}kov, L. P. and Dzyaloshinski, I. E. },
  publisher = {Dover Publications},
  address = {New York},
  year = {1975}
}

@article{clogston:prl1962,
  title = {{Upper Limit for the Critical Field in Hard Superconductors}},
  author = {Clogston, A. M.},
  journal = {Phys. Rev. Lett.},
  volume = {9},
  issue = {6},
  pages = {266--267},
  year = {1962},
  month = {Sep},
  publisher = {American Physical Society},
  doi = {10.1103/PhysRevLett.9.266},
  url = {https://link.aps.org/doi/10.1103/PhysRevLett.9.266}
}

@article{chandrasekhar:apl1962,
  title={{A note on the maximum critical field of high-field superconductors}},
  author={Chandrasekhar, BS},
  journal={Appl. Phys. Letters},
  volume={1},
  pages={7--8},
  year={1962},
  publisher={Westinghouse Research Labs., Pittsburgh},
  url = {https://pubs.aip.org/aip/apl/article/1/1/7/976920/A-NOTE-ON-THE-MAXIMUM-CRITICAL-FIELD-OF-HIGH-FIELD},
}

@article{jaccarino:prl1962,
  title = {{Ultra-High-Field Superconductivity}},
  author = {Jaccarino, V. and Peter, M.},
  journal = {Phys. Rev. Lett.},
  volume = {9},
  issue = {7},
  pages = {290--292},
  numpages = {0},
  year = {1962},
  month = {Oct},
  publisher = {American Physical Society},
  doi = {10.1103/PhysRevLett.9.290},
  url = {https://link.aps.org/doi/10.1103/PhysRevLett.9.290}
}

@article{sarma:jpcs1963,
  title = {{On the influence of a uniform exchange field acting on the spins of the conduction electrons in a superconductor}},
  journal = {Journal of Physics and Chemistry of Solids},
  volume = {24},
  number = {8},
  pages = {1029-1032},
  year = {1963},
  doi = {https://doi.org/10.1016/0022-3697(63)90007-6},
  url = {https://www.sciencedirect.com/science/article/pii/0022369763900076},
  author = {G. Sarma}
}

@article{berezinskii:jetplett1974,
  title={{New model of the anisotropic phase of superfluid $^3$He}},
  author={Berezinskii, VL},
  journal={JETP Lett.},
  volume={20},
  number={9},
  pages={287--289},
  year={1974},
  url={http://jetpletters.ru/ps/1792/article_27363.pdf}
}

@article{meul:prl1984,
  title = {{Observation of Magnetic-Field-Induced Superconductivity}},
  author = {Meul, H. W. and Rossel, C. and Decroux, M. and Fischer, \O{} and Remenyi, G. and Briggs, A.},
  journal = {Phys. Rev. Lett.},
  volume = {53},
  issue = {5},
  pages = {497--500},
  numpages = {0},
  year = {1984},
  month = {Jul},
  publisher = {American Physical Society},
  doi = {10.1103/PhysRevLett.53.497},
  url = {https://link.aps.org/doi/10.1103/PhysRevLett.53.497}
}

@article{uji:nat2001,
  title={{Magnetic-field-induced superconductivity in a two-dimensional organic conductor}},
  author={Uji, Shinya and Shinagawa, H and Terashima, T and Yakabe, T and Terai, Y and Tokumoto, M and Kobayashi, A and Tanaka, H and Kobayashi, H},
  journal={Nature},
  volume={410},
  number={6831},
  pages={908--910},
  year={2001},
  publisher={Nature Publishing Group UK London},
  url={https://www.nature.com/articles/35073531}
}

@article{frigeri:prl2004,
  title = {{Superconductivity without Inversion Symmetry: MnSi versus ${\mathrm{C}\mathrm{e}\mathrm{P}\mathrm{t}}_{3}\mathrm{S}\mathrm{i}$}},
  author = {Frigeri, P. A. and Agterberg, D. F. and Koga, A. and Sigrist, M.},
  journal = {Phys. Rev. Lett.},
  volume = {92},
  issue = {9},
  pages = {097001},
  year = {2004},
  month = {Mar},
  publisher = {American Physical Society},
  doi = {10.1103/PhysRevLett.92.097001},
  url = {https://link.aps.org/doi/10.1103/PhysRevLett.92.097001}
}

@article{aoki:jpsj2009,
  author = {Aoki ,Dai and D. Matsuda ,Tatsuma and Taufour ,Valentin and Hassinger ,Elena and Knebel ,Georg and Flouquet ,Jacques},
  title = {{Extremely Large and Anisotropic Upper Critical Field and the Ferromagnetic Instability in UCoGe}},
  journal = {Journal of the Physical Society of Japan},
  volume = {78},
  number = {11},
  pages = {113709},
  year = {2009},
  doi = {10.1143/JPSJ.78.113709},
  URL = {https://doi.org/10.1143/JPSJ.78.113709}
}

@article{asano:prb2015,
  title = {{Odd-frequency Cooper pairs in two-band superconductors and their magnetic response}},
  author = {Asano, Yasuhiro and Sasaki, Akihiro},
  journal = {Phys. Rev. B},
  volume = {92},
  issue = {22},
  pages = {224508},
  year = {2015},
  month = {Dec},
  publisher = {American Physical Society},
  doi = {10.1103/PhysRevB.92.224508},
  url = {https://link.aps.org/doi/10.1103/PhysRevB.92.224508}
}

@article{ramires:prb2016,
  title = {{Identifying detrimental effects for multiorbital superconductivity: Application to ${\mathrm{Sr}}_{2}{\mathrm{RuO}}_{4}$}},
  author = {Ramires, Aline and Sigrist, Manfred},
  journal = {Phys. Rev. B},
  volume = {94},
  issue = {10},
  pages = {104501},
  numpages = {13},
  year = {2016},
  month = {Sep},
  publisher = {American Physical Society},
  doi = {10.1103/PhysRevB.94.104501},
  url = {https://link.aps.org/doi/10.1103/PhysRevB.94.104501}
}

@article{ramires:prb2018,
  title = {{Tailoring ${T}_{c}$ by symmetry principles: The concept of superconducting fitness}},
  author = {Ramires, Aline and Agterberg, Daniel F. and Sigrist, Manfred},
  journal = {Phys. Rev. B},
  volume = {98},
  issue = {2},
  pages = {024501},
  year = {2018},
  month = {Jul},
  publisher = {American Physical Society},
  doi = {10.1103/PhysRevB.98.024501},
  url = {https://link.aps.org/doi/10.1103/PhysRevB.98.024501}
}

@article{aoki:jpsj2019,
  author = {Aoki ,Dai and Ishida ,Kenji and Flouquet ,Jacques},
  title = {{Review of U-based Ferromagnetic Superconductors: Comparison between UGe$_2$, URhGe, and UCoGe}},
  journal = {Journal of the Physical Society of Japan},
  volume = {88},
  number = {2},
  pages = {022001},
  year = {2019},
  doi = {10.7566/JPSJ.88.022001},
  URL = {https://doi.org/10.7566/JPSJ.88.022001}
}

@article{aoki:jpsj2020,
  author = {Aoki ,Dai and Honda ,Fuminori and Knebel ,Georg and Braithwaite ,Daniel and Nakamura ,Ai and Li ,DeXin and Homma ,Yoshiya and Shimizu ,Yusei and Sato ,Yoshiki J. and Brison ,Jean-Pascal and Flouquet ,Jacques},
  title = {{Multiple Superconducting Phases and Unusual Enhancement of the Upper Critical Field in UTe$_2$}},
  journal = {Journal of the Physical Society of Japan},
  volume = {89},
  number = {5},
  pages = {053705},
  year = {2020},
  doi = {10.7566/JPSJ.89.053705},
  URL = {https://doi.org/10.7566/JPSJ.89.053705}
}

@article{triola:annphys2020,
  author = {Triola, Christopher and Cayao, Jorge and Black-Schaffer, Annica M.},
  title = {{The Role of Odd-Frequency Pairing in Multiband Superconductors}},
  journal = {Annalen der Physik},
  volume = {532},
  number = {2},
  pages = {1900298},
  doi = {https://doi.org/10.1002/andp.201900298},
  url = {https://onlinelibrary.wiley.com/doi/abs/10.1002/andp.201900298},
  year = {2020}
}

@article{cao:nat2021,
  title={{Pauli-limit violation and re-entrant superconductivity in moir{\'e} graphene}},
  author={Cao, Yuan and Park, Jeong Min and Watanabe, Kenji and Taniguchi, Takashi and Jarillo-Herrero, Pablo},
  journal={Nature},
  volume={595},
  number={7868},
  pages={526--531},
  year={2021},
  publisher={Nature Publishing Group UK London},
  url={https://www.nature.com/articles/s41586-021-03685-y}
}

@article{sato:prb2024,
  title = {{Discontinuous transition to a superconducting phase}},
  author = {Sato, Takumi and Kobayashi, Shingo and Asano, Yasuhiro},
  journal = {Phys. Rev. B},
  volume = {110},
  issue = {14},
  pages = {144503},
  year = {2024},
  month = {Oct},
  publisher = {American Physical Society},
  doi = {10.1103/PhysRevB.110.144503},
  url = {https://link.aps.org/doi/10.1103/PhysRevB.110.144503}
}

@article{sato:arxiv2503,
    title={{Finite-momentum superconducting states due to odd-frequency Cooper pairing correlations}}, 
    author={Takumi Sato and Satoru Hayami and Shingo Kobayashi and Yasuhiro Asano},
    year={2026},
    journal={arXiv:2503.01673},
    archivePrefix={arXiv},
    primaryClass={cond-mat.supr-con},
    url={https://arxiv.org/abs/2503.01673}, 
}

@article{kayatz:arXiv2609,
  title={{Generalized conditions for odd-frequency pairing in superconducting systems}}, 
  author={Florian Kayatz and Annica M. Black-Schaffer and Jorge Cayao},
  year={2026},
  journal={arXiv:2609.24827},
  url={https://arxiv.org/abs/2609.24827}
}

@article{maryenko:sciadv2026,
  author = {Denis Maryenko  and Minoru Kawamura  and Igor V. Maznichenko  and Sergey Ostanin  and Ding Zhang  and Markus Kriener  and Vitalii K. Dugaev  and Evgeny Ya. Sherman  and Arthur Ernst  and Masashi Kawasaki },
  title = {{Reentrant superconductivity at an oxide heterointerface}},
  journal = {Science Advances},
  volume = {12},
  number = {26},
  pages = {eaeg0460},
  year = {2026},
  doi = {10.1126/sciadv.aeg0460},
  URL = {https://www.science.org/doi/abs/10.1126/sciadv.aeg0460},
}

@article{sano:prb2026,
  title = {{Low-temperature anomaly and anisotropy of critical magnetic fields in transition metal dichalcogenide superconductors}},
  author = {Sano, Tomoya and Tabata, Kota and Sasaki, Akihiro and Asano, Yasuhiro},
  journal = {Phys. Rev. B},
  volume = {114},
  issue = {2},
  pages = {024506},
  numpages = {9},
  year = {2026},
  month = {Jul},
  publisher = {American Physical Society},
  doi = {10.1103/y9k6-221l},
  url = {https://link.aps.org/doi/10.1103/y9k6-221l}
}

@article{sano:arXiv2602,
  title={{Reentrant Superconductivity in Zeeman Fields}}, 
  author={Tomoya Sano and Kota Tabata and Satoshi Ikegaya and Yasuhiro Asano},
  journal = {arXiv:2602.14507},
  year={2026},
  url={https://arxiv.org/abs/2602.14507}, 
}

@article{sano:arXiv2610,
  title={{Pressure-induced superconductivity in a bilayer metal}}, 
  author={Tomoya Sano and Satoshi Ikegaya and Shingo Kobayashi and Yasuhiro Asano},
  journal = {arXiv:2610.27664},
  year={2026},
  url={https://arxiv.org/abs/2610.27664}, 
}

@article{tabata:arXiv2611,
  title={{Spin-triplet superconductivity induced by Zeeman fields}}, 
  author={Kota Tabata and Tomoya Sano and Satoshi Ikegaya and Yasuhiro Asano},
  journal = {arXiv:2611.36838},
  year={2026},
  url={https://arxiv.org/abs/2611.36838}, 
}

@article{yang:nat2026,
  title={{Field re-entrant superconductivity in Eu-doped infinite-layer nickelates}},
  author={Yang, Mingwei and Tang, Jiayin and Wu, Xianfeng and Wang, Heng and Xu, Wenjing and Huang, Haoliang and Pei, Zhicheng and Meng, Wenjie and Kuang, Guangli and Yang, Ming and others},
  journal={Nature},
  pages={1052},
  volume = {653},
  year={2026},
  url={https://www.nature.com/articles/s41586-026-10547-y},
  publisher={Nature Publishing Group UK London}
}
\bibliographystyle{jpsj}

\end{document}